\documentclass[lettersize,journal]{IEEEtran}
\usepackage{amsmath,amsfonts,amssymb}
\usepackage{array}
\usepackage{orcidlink}
\usepackage{textcomp}
\usepackage{stfloats}
\usepackage{url}
\usepackage{graphicx}
\usepackage{cite}
\usepackage{booktabs}
\usepackage{multirow}
\usepackage{xcolor}
\usepackage{wasysym}
\usepackage{tabularx}
\usepackage{listings}
\usepackage[caption=false,font=footnotesize]{subfig}
\usepackage{tikz}
\usetikzlibrary{positioning, arrows.meta, shapes.geometric, fit, backgrounds}
\usepackage{pgfplots}
\pgfplotsset{compat=1.18}
\usepgfplotslibrary{fillbetween}
\usepackage{pgfplotstable}
\definecolor{scD}{RGB}{186, 117, 23}
\definecolor{scE}{RGB}{134, 64, 184}
\definecolor{boxblue}{RGB}{152, 198, 234}

\lstdefinestyle{json}{
  basicstyle=\ttfamily\scriptsize, breaklines=true, frame=single,
  captionpos=b, columns=fullflexible, aboveskip=4pt, belowskip=2pt}

\newcommand{\fc}{\CIRCLE}
\newcommand{\nc}{\textcolor{black!45}{\Circle}}
\newcommand{\na}{\textcolor{black!45}{n/a}}

\begin{document}

\title{Attribute-Based Zero Trust Authorization With Per-Message Policies for MQTT-Based Aircraft Cabin IoT}

\author{Niklas~Kuse~\orcidlink{0009-0002-6124-0617},
        Gustavo~de~Carvalho~Bertoli~\orcidlink{0000-0003-1940-8295},
        Nilesh~Vyas~\orcidlink{0009-0008-6001-0901},
        Mohammad~Hamad~\orcidlink{0000-0002-9049-7254}, and~Sebastian~Steinhorst~\orcidlink{0000-0002-4096-2584},~\IEEEmembership{Senior Member,~IEEE}%

\thanks{Niklas Kuse, Mohammad Hamad, and Sebastian Steinhorst are
with the TUM School of Computation, Information and Technology, Technical University of Munich, 80333 Munich, Germany.}%
\thanks{Gustavo de Carvalho Bertoli and Nilesh Vyas are with Airbus Central R\&T, 82024 Taufkirchen, Germany.}%
\thanks{This work has been submitted to the IEEE for possible publication. Copyright may be transferred without notice, after which this version may no longer be accessible.}}

\markboth{Preprint under review}%
{Kuse \MakeLowercase{\textit{et al.}}: Zero Trust Authorization for MQTT-Based Aircraft Cabin IoT}

\maketitle

\begin{abstract}
The ARINC~853 standard introduces Cabin Secure Media-Independent Messaging (CSMIM), an MQTT-based protocol that connects previously unconnected aircraft cabin IoT devices to a shared communication channel. This shared channel makes access control essential, yet existing Zero Trust approaches for MQTT neither address CSMIM nor evaluate scalability across publishers, subscribers, and attributes. This paper presents an attribute-based access control (ABAC) solution that meets the requirements of CSMIM and of long-lived, multi-vendor cabin deployments without modifying brokers, the protocol, or clients that do not use message policies. We further introduce \emph{message policies}, publisher-provided access policies for individual messages that require neither prior policy registration nor key exchange. 
We evaluated the solution in a load test with broker, enforcement point, and decision point sharing a single core of a single-board computer, using 250 runs per scenario and a baseline without policy enforcement. 
Scaling each dimension while holding the others at 50 publishers, 50 subscribers, and 10 attributes, we bracket the capacity boundaries at 50--100 attributes, 100--200 subscribers, and 100--200 publishers. The observations are consistent with two saturation mechanisms: a throughput limit in the enforcement-decision request path (highest stable throughput 333 packets/s) for publishers and subscribers, and growing policy-evaluation cost for attributes. 
No unauthorized message was delivered in any of 3,247 runs, and in stable scenarios enforcement added 10--21\,ms to the median end-to-end latency. The solution is thus feasible for CSMIM cabin deployments that stay below about 333 packets/s and 50 attributes per decision on such hardware.
\end{abstract}


\section{Introduction}
\IEEEPARstart{C}{onnecting} previously unconnected systems in the aircraft cabin is the goal of the ARINC~853 standard~\cite{csmim_standard}. Released in 2024, it introduced Cabin Secure Media-Independent Messaging (CSMIM), an open platform that provides a standardized communication backbone for cabin sensors and devices that previously used their own, unconnected media~\cite{csmim_standard}. Aircraft operations create a dynamic environment whose requirements for data access, privacy, and security change with aircraft type, route, destination, and position.

CSMIM relies on the Message Queuing Telemetry Transport (MQTT) protocol~\cite{mqtt_standard}. It states general requirements for protecting shared data but leaves the implementation and architecture of these security measures open~\cite{csmim_standard}. Zero Trust Architecture (ZTA), built on the principle \emph{never trust, always verify}, is a promising framework for securing Internet of Things (IoT) deployments; however, its continuous security checks raise scalability, latency, and access-delay concerns~\cite{mthethwa_iam-based_2025}. Prior research integrates Zero Trust (ZT) principles into MQTT~\cite{james_novel_2025, colombo_access_2018, gabillon_access_2019, la_marra_improving_2017}. However, no prior work addresses ZT for CSMIM; existing scalability evaluations scale either clients or attributes, but not both; and several ran on powerful machines that do not reflect the IoT setting~\cite{dallel_secure_2021, james_novel_2025, bruno_enforcing_2019, singh_secure_2015}. Because aircraft remain in service for many years, the capacity limits of a deployed solution must be known in advance.

A ZTA comprises authentication, authorization, and trust evaluation~\cite{he_survey_2022}. We focus on \emph{authorization}: we consider CSMIM clients that are authenticated, valid protocol participants but act maliciously at the authorization layer by sending \texttt{PUBLISH} and \texttt{SUBSCRIBE} packets to topics they are not authorized to access. We address two research questions:
\begin{itemize}
\item \textbf{RQ1:} Which access control model satisfies the ZT principles and the requirements of an aircraft cabin IoT deployment?
\item \textbf{RQ2:} How effectively does a dynamic access control solution scale on constrained IoT hardware while satisfying the identified requirements?
\end{itemize}
This paper makes three contributions:
\begin{enumerate}
\item \emph{Message policies}: publisher-defined access policies created and attached to a single message at publish time, unlike the user policies of prior proxy-based ABAC~\cite{colombo_access_2018}, which apply to groups of messages. They require no prior registration or key distribution and no protocol changes; publishers using them wrap their payload in a JSON envelope.
\item A broker-agnostic, proxy-based ABAC enforcement architecture for CSMIM that authorizes every \texttt{PUBLISH} and \texttt{SUBSCRIBE} at the broker boundary, without changes to the broker or to clients that do not use message policies.
\item A scalability evaluation on one core of a single-board computer, the first to scale publishers, subscribers, and attributes in one study; with a no-enforcement baseline and 250 runs per scenario, it brackets capacity boundaries (50--100 attributes, 100--200 publishers, 100--200 subscribers), identifies two saturation mechanisms, and yields deployment guidelines; no unauthorized message was delivered in any run.
\end{enumerate}

\section{Background and Related Work}\label{sec:background}
\subsection{Zero Trust Architecture (ZTA)}
In contrast to perimeter-based security, where a subject is authorized once and subsequently trusted inside its perimeter~\cite{he_survey_2022}, a ZTA trusts no subject, device, or network by default and verifies every individual request~\cite{nist_zta, he_survey_2022, ramezanpour_intelligent_2022}. Among the principles of NIST SP~800-207, access is granted individually per session, and \emph{dynamic policies} check access using the observable state of subject, object, and context~\cite{nist_zta}. A Policy Enforcement Point (PEP) intercepts every request and forwards it to a Policy Decision Point (PDP), which grants or denies it~\cite{nist_zta}.

\subsection{Message Queuing Telemetry Transport (MQTT)}
MQTT follows the publish/subscribe pattern: publishers send messages to hierarchical \emph{topics} (e.g., \path{data/pax/seat/3/status}), and a broker forwards them to all subscribers whose topic filter matches. Filters may contain the single-level wildcard \texttt{+} and the trailing multi-level wildcard \texttt{\#}. Three Quality of Service (QoS) levels provide at-most-once to exactly-once delivery~\cite{mqtt_standard}. Security is non-normative in the standard~\cite{mqtt_standard}; in a scan of public brokers, 60\% accepted subscriptions without credentials~\cite{harsha_analysis_2018}.

\subsection{Cabin Secure Media-Independent Messaging (CSMIM)}
In CSMIM, cabin systems such as lighting, seats, and galley equipment exchange data and services~\cite{csmim_standard}. It requires MQTT version~5 and maps its operations to topics of the form \path{<version>/<action>/[<username>/]<object-path>/<resource-id>}. The \texttt{data} and \texttt{restricted/data} actions carry readable resources (READ/OBSERVE map to \texttt{SUBSCRIBE}, NOTIFY/SEND to \texttt{PUBLISH}); WRITE and EXECUTE use the \texttt{command} action with the issuer's username and confirmed via the \texttt{response} action under an otherwise identical topic. The standard requires TLS with mutual authentication and designates the broker as the sole entity responsible for access control. It requires that command--response communication be private to the two clients, that clients publish data only on object paths they own, and that restricted data use \texttt{restricted/data} without wildcard subscriptions. As the access control mechanism, it names Role-Based Access Control (RBAC) but later gives an Access Control List (ACL) example~\cite{csmim_standard}, leaving the choice ambiguous. 

\subsection{Access Control Models}
We consider five models used in the related work or in CSMIM. An \emph{ACL} lists, per object, each subject's permissions~\cite{sandhu_access_1994}. \emph{RBAC} assigns permissions to roles but suffers from role explosion and lacks context~\cite{owoade_advances_2023}. \emph{ABAC} evaluates policies over attributes of subject, object, and environment without referencing specific subjects~\cite{hu_guide_2014}. \emph{Usage control (UCON)} adds continuous authorization and obligations, but client-side usage control needs a trusted computing base on the client~\cite{park_uconabc_2004}. \emph{Capability-based access control (CapBAC)} encodes permissions in transferable tokens; early revocation and context are difficult~\cite{gusmeroli_capability-based_2013, ouaddah_access_2017}.

\subsection{Related Work}
Table~\ref{tab:related} compares MQTT-specific authorization work. Broker-side solutions modify the broker~\cite{neisse_enforcement_2014, la_marra_improving_2017, james_novel_2025}; the UCON broker of~\cite{la_marra_improving_2017} slows down with more attributes on a Raspberry Pi~3. Proxy-based ABAC by Colombo et al.~\cite{colombo_access_2018, colombo_regulating_2021, colombo_efficient_2022} needs no client or broker changes and supports \emph{user preferences} set by data owners, with increasing transmission time through the proxy. The XACML-based system of Gabillon et al. and Bruno et al.~\cite{gabillon_access_2019, bruno_enforcing_2019} (policy model in~\cite{gabillon_security_2018}) delivers messages in under 0.25\,s for up to 1,000 subscribers on non-constrained hardware. Further approaches use CapBAC tokens~\cite{niruntasukrat_authorization_2016, fremantle_federated_2014, dallel_secure_2021}, end-to-end encryption (E2EE)~\cite{hamad_spps_2021, hamad_seemqtt_2023, singh_secure_2015, rizzardi_aups_2016}, ACLs~\cite{liu_security-enhanced_2024, akshatha_mqtt_2023, upadhyay_mqtt_2016}, or UCON with CapBAC~\cite{lohachab_ecc_2019}.

\emph{Research gap.} Broker-side solutions are bound to one broker implementation, CapBAC cannot add restrictions to an issued token, and cryptographic approaches move enforcement into the clients, which must then be changed. No MQTT access control work we identified (Table~\ref{tab:related}) supports \emph{message policies}, i.e., publisher-defined policies attached to a single message (unlike user policies, which apply to a group of messages) and evaluated without prior key distribution or policy registration. Ciphertext-policy attribute-based encryption (CP-ABE)~\cite{singh_secure_2015} could realize them with a per-message key, but its reported key generation times of 588\,ms to 19,177\,ms on a 3\,GHz CPU are infeasible for constrained hardware; because its keys are shared per publisher and topic, we classify it as supporting user policies. Furthermore, all prior evaluations scale either the number of publishers/subscribers or the number of attributes, and none evaluates all three dimensions in a single study.

\begin{table*}[!t]
\centering
\caption{Related Work by Features and Scalability Evaluation. Expr./User/Msg.\ pol.: conditional rules over attributes / publisher policies per message group / per message; Deleg.: rights delegation; Distr.: distributed authorization; \#Attr/\#Pub/\#Sub: scaled dimensions; AC HW: least powerful hardware running the access control. \fc~yes/scaled; \nc~no/not scaled; \na~no attributes; --~not evaluated.}
\label{tab:related}
\footnotesize
\setlength{\tabcolsep}{3.2pt}
\renewcommand{\arraystretch}{0.92}
\resizebox{\textwidth}{!}{%
\begin{tabular}{l l c c c c c c c c | c c c l}
\toprule
& & \multicolumn{8}{c|}{\textbf{Features}} & \multicolumn{4}{c}{\textbf{Scalability evaluation}}\\
\cmidrule(lr){3-10}\cmidrule(lr){11-14}
\textbf{Work} & \textbf{Model} & \textbf{Proxy} & \textbf{Expr. pol.} & \textbf{E2EE} & \textbf{User pol.} & \textbf{Msg. pol.} & \textbf{Deleg.} & \textbf{Context} & \textbf{Distr.} & \textbf{\#Attr} & \textbf{\#Pub} & \textbf{\#Sub} & \textbf{AC HW}\\
\midrule
James et al.~\cite{james_novel_2025} & ABAC & \nc & \fc & \nc & \nc & \nc & \nc & \fc & \nc & \nc & \fc & \fc & Powerful multi-core\\
Gabillon/Bruno et al.~\cite{gabillon_access_2019, bruno_enforcing_2019} & ABAC & \fc & \fc & \nc & \nc & \nc & \nc & \fc & \nc & \nc & \nc & \fc & i7 quad-core\\
Colombo et al.~\cite{colombo_access_2018, colombo_regulating_2021, colombo_efficient_2022} & ABAC & \fc & \fc & \nc & \fc & \nc & \nc & \fc & \nc & \nc & \fc & \fc & RPi~3\\
Gabillon and Bruno~\cite{gabillon_security_2018} & ABAC & \nc & \fc & \nc & \nc & \nc & \nc & \fc & \nc & -- & -- & -- & --\\
Rizzardi et al.~\cite{rizzardi_aups_2016} & ABAC & \nc & \nc & \fc & \nc & \nc & \nc & \nc & \nc & -- & -- & -- & --\\
Dallel et al.~\cite{dallel_secure_2021} & CapBAC & \nc & \fc & \nc & \nc & \nc & \fc & \fc & \nc & \na & \nc & \nc & i7 3.5\,GHz$^\dagger$\\
Niruntasukrat et al.~\cite{niruntasukrat_authorization_2016} & CapBAC & \nc & \nc & \nc & \nc & \nc & \fc & \nc & \nc & -- & -- & -- & --\\
Fremantle et al.~\cite{fremantle_federated_2014} & CapBAC & \nc & \nc & \nc & \fc & \nc & \nc & \nc & \nc & -- & -- & -- & --\\
Lohachab and Karambir~\cite{lohachab_ecc_2019} & CapBAC/UCON & \nc & \nc & \nc & \nc & \nc & \nc & \nc & \nc & -- & -- & -- & --\\
La Marra et al.~\cite{la_marra_improving_2017} & UCON & \nc & \fc & \nc & \nc & \nc & \nc & \fc & \nc & \fc & \nc & \nc & RPi~3\\
Neisse et al.~\cite{neisse_enforcement_2014} & UCON & \nc & \fc & \nc & \nc & \nc & \nc & \fc & \nc & -- & -- & -- & --\\
Liu et al.~\cite{liu_security-enhanced_2024} & ACL & \nc & \nc & \fc & \nc & \nc & \nc & \nc & \nc & -- & -- & -- & --\\
Akshatha and Kumar~\cite{akshatha_mqtt_2023} & ACL & \nc & \nc & \fc & \nc & \nc & \nc & \nc & \fc & -- & -- & -- & --\\
Upadhyay et al.~\cite{upadhyay_mqtt_2016} & ACL & \nc & \nc & \nc & \nc & \nc & \nc & \nc & \nc & -- & -- & -- & --\\
Hamad et al.~\cite{hamad_seemqtt_2023} & KeyNote & \nc & \fc & \fc & \fc & \nc & \fc & \fc & \fc & \nc & \nc & \nc & ESP32 + RPi~4$^\dagger$\\
Hamad et al.~\cite{hamad_spps_2021} & KeyNote & \nc & \fc & \fc & \fc & \nc & \fc & \fc & \nc & \nc & \nc & \nc & RPi~3~B+$^\dagger$\\
Singh et al.~\cite{singh_secure_2015} & ABE & \nc & \fc & \fc & \fc & \nc & \nc & \fc & \nc & \fc & \nc & \nc & Core Duo 3\,GHz\\
\midrule
\textbf{This work} & ABAC & \fc & \fc & \nc & \nc & \fc & \nc & \fc$^\ddagger$ & \nc & \fc & \fc & \fc & RPi~4 (1 core)\\
\bottomrule
\multicolumn{14}{l}{\scriptsize $^\ddagger$Supported by design; runtime context updates were not load-tested. $^\dagger$Scalability evaluated along other dimensions (delegation depth and policy scale~\cite{dallel_secure_2021}; number of KeyStores and message size~\cite{hamad_seemqtt_2023, hamad_spps_2021}).}
\end{tabular}}
\end{table*}

\section{System Context, Threat Model, and Requirements}\label{sec:requirements}
\emph{Constraints.} The solution must comply with CSMIM, which requires MQTT~v5 and makes the broker the exclusive component responsible for access control~\cite{csmim_standard}. Enforcement must therefore run on the broker's hardware. 
In a cabin, the broker runs on an embedded cabin server whose hardware constraints are not publicly specified; we therefore constrain the solution to a single-board computer. 
Because multi-core processors complicate airborne certification (AMC~20-193~\cite{european_union_aviation_safety_agency_amc_2022}), we conservatively restrict it to one core, a deployment assumption rather than a CSMIM requirement.

\emph{Trust assumptions and threat model.} Our scope is authorization: we assume that the client--broker channel is protected with TLS and that clients have been mutually authenticated by a separate, preceding system, as CSMIM requires. Following CSMIM, the broker is fully trusted, so end-to-end encryption is not required; because PEP and PDP are deployed as part of the broker (Section~\ref{sec:architecture}), the trusted base comprises broker, PEP, PDP, and the administrator who defines policies and attributes. We consider \emph{malicious clients}: authenticated, MQTT~v5-conformant participants that subscribe to restricted topics or publish to topics they are not allowed to publish to. Compromised infrastructure, administrator misuse, and authorized clients passing data on to unauthorized ones are beyond what broker-side access control can prevent; these and other attacks are out of scope. Within this scope, every request is evaluated dynamically, and no approval is granted based on authenticated identity alone.

\emph{Requirements.} From CSMIM and the operational characteristics of cabin IoT, we derive six design requirements: \textbf{R1}~the solution must operate within CSMIM, i.e., with MQTT~v5; \textbf{R2}~access control must appear to clients as part of the broker, the only component CSMIM makes responsible for it; \textbf{R3}~clients must be authorized for every \texttt{PUBLISH} and \texttt{SUBSCRIBE} they send and receive; \textbf{R4}~fine-grained, context-based policies must be possible; \textbf{R5}~publishers must be able to impose additional access restrictions on their published messages, since CSMIM topics are standardized, location-based object paths and administrator policies alone cannot protect messages containing intellectual property; and \textbf{R6}~clients and brokers must not require changes beyond minor configuration, since upgrading delivered aircraft is expensive.

\section{Proposed Access Control Solution}\label{sec:design}
\subsection{Choice of Access Control Model (RQ1)}\label{sec:choice}
Any model can authorize every message, since this is a property of the PEP/PDP architecture. The models differ in whether they support ZT's \emph{dynamic policies} over the observable state of subject, object, and context~\cite{nist_zta}: ACL, CapBAC, and RBAC cannot without changing their core concepts, which leaves ABAC and UCON.

Our use case adds three criteria: 1) access control must not depend on identities, since publish/subscribe deliberately decouples clients that do not know each other; 2) the PDP must be able to refer to clients at authorization time based on generic features; and 3) clients must be addressable without enumerating every access combination in advance. ACL violates 1); CapBAC violates 2), because an issued token no longer references the client, so further restrictions cannot be added; RBAC violates 3), because publisher-specific targeting would require dedicated roles per group and lead to role explosion. 
UCON's continuous authorization brings little benefit: most MQTT accesses are single accesses, and wildcard subscriptions cannot be fully evaluated at subscription time, so each delivered packet must be authorized individually anyway. In addition, client-side usage control would require trusted client hardware (violating R6), and continuous observation adds computational cost. 
ABAC satisfies all three criteria and decides at access time on the latest information, which makes message policies possible. \emph{We therefore select ABAC}, which can also express role-like rules as attributes, as our data access policy does with the client's domain. Although CSMIM does not require protecting all messages~\cite{csmim_standard}, we follow ZT and authorize every one.

\subsection{System Architecture}\label{sec:architecture}
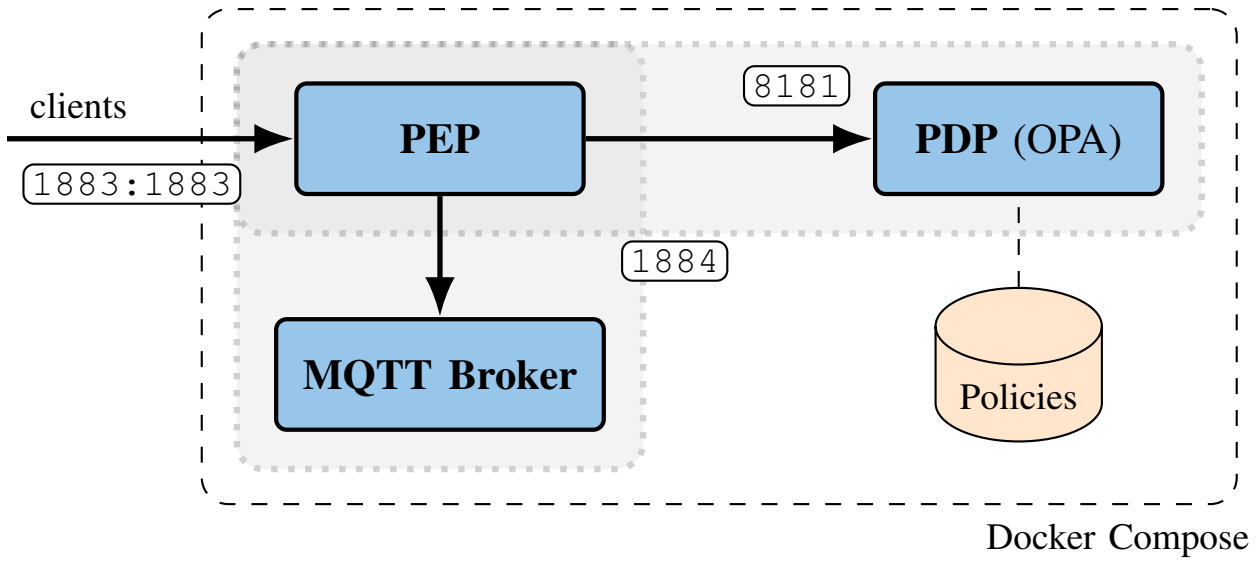
\begin{figure}[!t]
\centering
\begin{tikzpicture}[font=\footnotesize,
  container/.style={rectangle, draw, thick, fill=boxblue, inner sep=5pt, minimum width=1.9cm, rounded corners=2pt, align=center, text height=1.8ex, text depth=.6ex},
  net/.style={dotted, line width=1.2pt, opacity=0.3, inner sep=7pt, rounded corners=5pt, fill=black!15, draw=black!60},
  port/.style={draw, fill=white, font=\scriptsize\ttfamily, inner sep=1.5pt, rounded corners=2pt},
  volume/.style={cylinder, draw, shape border rotate=90, minimum width=1.1cm, aspect=.5, fill=orange!20, font=\scriptsize}]
  \node[container] (pep) {\textbf{PEP}};
  \node[container, below=0.8cm of pep] (mqtt) {\textbf{MQTT Broker}};
  \node[container, right=1.9cm of pep] (pdp) {\textbf{PDP} (OPA)};
  \node[volume, below=0.6cm of pdp] (vol) {Policies};
  \coordinate (netNW) at (mqtt.west |- pep.north);
  \begin{scope}[on background layer]
    \node[net, fit=(netNW) (mqtt) (pep)] (n1) {};
    \node[net, fit=(netNW) (pdp) (pep)] (n2) {};
  \end{scope}
  \draw[Latex-, line width=1pt] (pep.west) -- ++(-1.9,0) node[above, pos=0.75, font=\scriptsize] {clients};
  \node[port, left=0.35cm of pep, yshift=-0.3cm] {1883:1883};
  \draw[-Latex, line width=1pt] (pep.south) -- (mqtt.north);
  \node[port, right=0.1cm of mqtt, yshift=0.75cm] {1884};
  \draw[-Latex, line width=1pt] (pep.east) -- (pdp.west);
  \node[port, left=0.15cm of pdp, yshift=0.35cm] {8181};
  \draw[dashed] (vol) -- (pdp);
  \begin{scope}[on background layer]
    \node[draw, dashed, rounded corners=5pt, fit=(n1) (n2) (vol), inner sep=6pt, label={[font=\scriptsize]below right:Docker Compose}] {};
  \end{scope}
\end{tikzpicture}
\caption{System architecture. PEP, broker, and PDP run in one Docker Compose setup that exposes a single port. Port labels give the client-facing port (host:container), the broker port, and OPA's HTTP API port. Shaded areas are isolated networks; the broker and PDP cannot reach each other.}
\label{fig:architecture}
\end{figure}

R1 and R6 call for a broker-independent design: CSMIM does not prescribe a broker, and a broker plugin would neither work with arbitrary brokers nor satisfy R6. We therefore use a \emph{transparent proxy}: neither broker nor clients are aware of it. For R2, PEP, PDP, and broker form one Docker Compose setup exposing a single port (Fig.~\ref{fig:architecture}), externally indistinguishable from a broker with integrated access control. Only the PEP can reach both broker and PDP, so no packet reaches its recipient without PEP/PDP approval.

\subsection{Message Policies}\label{sec:mp}
Motivated by R5, \emph{message policies} let a publisher attach additional access policies to an individual message at publish time. They target the context or recipient attributes, e.g., to deliver data subject to intellectual-property restrictions only to clients of a specific manufacturer, or to restrict personal data by geolocation. They add to the administrator-defined policies and can only further restrict delivery, never bypass them.

To avoid protocol changes (R6), message policies are embedded as JSON in the \texttt{PUBLISH} payload (Listing~\ref{lst:mp}). Each rule consists of a \texttt{target} attribute prefixed with \texttt{client.} or \texttt{context.}, a \texttt{type} (number or string), a type-dependent operator \texttt{op} (strings: \texttt{equal}, \texttt{not\_equal}, \texttt{in}; numbers: \texttt{lower}, \texttt{higher}, \texttt{equal}), and a \texttt{value}. Rule $r_i$ is satisfied if and only if the target attribute exists ($e_i$), its type matches ($t_i$), and the comparison holds ($c_i$); a message with $m$ rules is delivered only if all rules hold (an absent or empty rule list imposes no restriction):
\begin{equation}
  r_i \Leftrightarrow e_i \wedge t_i \wedge c_i, \qquad
  \mathrm{deliver}_{\mathrm{MP}} \Leftrightarrow \textstyle\bigwedge_{i=1}^{m} r_i .
  \label{eq:mp}
\end{equation}
Listing~\ref{lst:mp} thus requires $\texttt{client.manufacturerID}=624$ and $\texttt{context.location}\in\{``\texttt{zone\_a}",``\texttt{zone\_b}"\}$. Since rules target the recipient, which a proxy cannot know in advance, they are evaluated only for packets from the broker to a subscriber. The PEP forwards the \texttt{distributionRules} array to the PDP as the \texttt{rules} input, then strips it and delivers only the \texttt{payload} value, so the recipient sees no trace of message policies. Publishers that use message policies must wrap their data in this envelope; clients that do not use them are unaffected.

\begin{lstlisting}[style=json, float=t, caption={MQTT \texttt{PUBLISH} payload with embedded message policies (\texttt{<data>}: application payload).}, label={lst:mp}]
{ "payload": <data>,
  "distributionRules": [
    { "target": "client.manufacturerID", "type": "number",
      "op": "equal", "value": 624 },
    { "target": "context.location", "type": "string",
      "op": "in", "value": ["zone_a", "zone_b"] } ] }
\end{lstlisting}

\subsection{Policy Enforcement Point (PEP)}\label{sec:pep}
The PEP is implemented in Go~1.26 for its lightweight concurrency. It expects MQTT~v5 packets and opens one broker connection per client connection, mirroring client identities to the broker; each connection is associated with the client ID of its \texttt{CONNECT} packet. Only \texttt{PUBLISH} and \texttt{SUBSCRIBE} packets provide access to data and are sent to the PDP; all other packets are forwarded without evaluation, so that control packets such as \texttt{PINGREQ} are not delayed. Connections and PDP requests run in separate goroutines, with message ordering preserved per connection and topic. To reduce HTTP API overhead between PEP and PDP, the PEP batches up to 200 packets received within a 2\,ms window, at the cost that the slowest decision delays its batch.

A blocked packet must still satisfy the sender's QoS expectations: for a blocked QoS~1/2 \texttt{PUBLISH}, the PEP generates the expected acknowledgments (including \texttt{PUBCOMP} for an intercepted \texttt{PUBREL}), and a blocked \texttt{SUBSCRIBE} receives a successful \texttt{SUBACK}. Clients thus cannot infer their permissions from error responses. Packets awaiting a PDP decision time out after 30\,s and are dropped.

\subsection{Policy Decision Point (PDP)}\label{sec:pdp}
We required the engine to 1) run as a standalone service, 2) hold policies, context, and client information, 3) accept context updates at runtime, and 4) evaluate multiple publisher-defined rules per request with attribute type checking. Open Policy Agent (OPA) natively meets all four: it runs as a service, stores persistent data with an update API, and Rego supports iteration and type checks~\cite{opa-docs}. Casbin is primarily an embedded library that stores no attributes and would need custom functions~\cite{casbin-overview}; in XACML, the evaluated attribute is fixed within the policy~\cite{oasis-xacml}, so message policies would require translating or transmitting full policies. We therefore run OPA~1.17.1 from the official Docker image \texttt{openpolicyagent/opa:1.17.1} in its own container.

For each request, the PEP sends the client ID, the topic or topic filter, the packet type, the direction (client$\rightarrow$broker, CB, or broker$\rightarrow$client, BC), and optional message policies (\texttt{rules}). The client ID refers to the sender on CB and to the receiver on BC. Persistent client attributes -- the client's \texttt{objectPath} (identical to its CSMIM object path), a unique \texttt{commandUsername}, and further \texttt{client.*} attributes -- and \texttt{context.*} attributes are stored in OPA and can be updated via its API. Evaluating an undefined attribute yields \emph{deny}; an absent \texttt{rules} attribute evaluates nothing.

\subsection{Access Control Policies}\label{sec:policies}
A batch entry point dispatches each request to a default-deny single-decision entry point, which checks that client ID, packet type, and direction are non-empty and dispatches by CSMIM action, packet type, and direction to four policies (Table~\ref{tab:dispatch}). \emph{Object Path Binding} (PB) requires that the topic's object path equals the client's \texttt{objectPath}; \emph{Command Authorization} (CA) requires that the topic's username equals the client's \texttt{commandUsername}; \emph{Data Access} (DA) restricts \texttt{data} and \texttt{restricted/data} by domain, the first object-path element: \texttt{crew} may access all domains, \texttt{pax} the \texttt{aircraft} and \texttt{pax} domains, \texttt{cargo} the \texttt{aircraft} domain, and \texttt{aircraft} none; and \emph{Message Policies} (MP) evaluates (\ref{eq:mp}). This realizes CSMIM's requirements that clients publish data only on their own object paths and that command--response communication is private to the two clients. Subscriptions may use wildcards as long as every segment inspected by the dispatched policy is fully specified (domain for DA, full object path for PB, username for CA). The policies were validated with 16 functional test cases covering the command--response pattern, private communication, domain restrictions, message policies, and missing attributes.

\begin{table}[!t]
\centering
\caption{Policy Dispatch by CSMIM Action, Packet Type, and Direction (CB: Client$\rightarrow$Broker; BC: Broker$\rightarrow$Client)}
\label{tab:dispatch}
\footnotesize
\begin{tabular}{@{}l c c c@{}}
\toprule
& \multicolumn{2}{c}{\textbf{PUBLISH}} & \textbf{SUBSCRIBE}\\
\cmidrule(lr){2-3}\cmidrule(lr){4-4}
\textbf{CSMIM action} & \textbf{CB} & \textbf{BC} & \textbf{CB}\\
\midrule
\texttt{command}         & CA & MP $\land$ PB & PB\\
\texttt{response}        & PB & MP $\land$ CA & CA\\
\texttt{data}            & PB & MP $\land$ DA & DA\\
\texttt{restricted/data} & PB & MP $\land$ DA & DA\\
\bottomrule
\end{tabular}
\end{table}

\section{Evaluation Methodology}\label{sec:method}
\subsection{Testbed}
Broker, PEP, and PDP ran on a Raspberry Pi~4 Model~B (1.8\,GHz quad-core, 8\,GB RAM, Raspberry Pi OS 64-bit, kernel~6.12), with all containers pinned to one core (\texttt{cpuset: "0"}); the host OS may use the remaining cores. As authentication is out of scope, the setup uses plain MQTT on port 1883. As broker we chose NanoMQ~0.24.14 (\texttt{emqx/nanomq:0.24-slim}) for its lightweight IoT design, with \texttt{parallel=1024}, \texttt{num\_taskq\_thread=1}, and \texttt{max\_taskq\_thread=2}. Load was generated with Locust in five Docker containers on a separate PC (Intel Core i7-1265U, 16\,GB RAM) via wired Ethernet. Each latency is the difference of two timestamps taken on the same machine (E2E latency on the PC, PEP and PDP times on the Raspberry~Pi), so no clock synchronization was needed. The \emph{baseline} is the same broker without PEP and PDP.

\subsection{Workload}
We scaled publishers, subscribers, and attributes per client independently, fixing the other two at $n_\text{pub}=50$, $n_\text{sub}=50$, and $n_\text{attr}=10$. Levels grew geometrically by a factor of 2 from $n=25$ until the system no longer reached a steady state (Table~\ref{tab:levels}). In each randomly sampled run, every client published or subscribed to a single topic, with object paths drawn from an exemplary cabin device topology (domains \texttt{aircraft}, \texttt{pax}, \texttt{crew}, \texttt{cargo}). Legitimate publishers used their own object path; bad actors used a different one. Legitimate subscribers chose an authorized publisher topic, bad actors a forbidden one. Starting at the deepest level, each level except the top was replaced by \texttt{\#} with 20\% probability. For each attribute, an expression was added to an administrator policy that legitimate clients satisfy and bad actors violate; publishers attached no message policies, so message policies were validated functionally (Section~\ref{sec:policies}) but not load-tested. The bad-actor share was 5\% (0\% for the baseline, which admits all packets). After a 10\,s connection phase, each publisher sent 100 packets at 1\,Hz with a random jitter of 0.2\,s; payloads (96--111 bytes, QoS~0) contained the publish timestamp and the bad-actor flag. Subscribers verified that no bad-actor packets were delivered to them.

\subsection{Measured Quantities}
We measure three nested latencies: the \emph{end-to-end (E2E) latency} of delivered packets, computed by subscribers from the payload timestamp; the \emph{PEP processing time} from arrival to final processing, including waiting for the PDP, blocked packets, and timeouts; and the \emph{PDP evaluation time} from OPA's decision logs (\texttt{timer\_rego\_query\_eval\_ns}), divided by batch size and counted once per batched packet. E2E latency contains two PEP passes, and each PEP pass contains the PDP time.

\subsection{Analysis Procedure}
\emph{Per-run aggregation.} Packets of one run share hardware, publishing interval, and fan-out, so they are not independent; to avoid pseudo-replication, each run is collapsed to its median, P95, and P99 after warm-up removal.

\emph{Warm-up removal.} We applied the Marginal Confidence Rule (MCR)~\cite{white_effective_1997} to each run, took the 90th percentile of the cutoffs per scenario, and used the maximum across the stable scenarios as global cutoff: 41.9\,s of the 100\,s test phase. Cutoffs were visually confirmed on the 1\,s window medians.

\emph{Steady-state classification.} Per-run 1\,s window medians are aggregated across runs by their median and 10th--90th-percentile spread. A scenario is \emph{stable} if, after warm-up, (i) the across-run median stays flat and (ii) the 90th percentile of the per-run window medians stays below the across-run median of the per-window P95; otherwise it is \emph{overloaded}.

\emph{Metric choice and sufficiency.} Raw E2E latencies are right-skewed (skewness 2.7--11.7), so we report median, P95, and P99 rather than mean and standard deviation. We collected 250 runs per scenario (45 for the baseline) and report, per scenario and metric, the mean of the per-run values with a distribution-free 95\% bootstrap confidence interval (CI)~\cite{hoefler_scientific_2015}, targeting a relative half-width of 5\%. The target was met everywhere (baseline included) except the tails at $n_\text{pub}=100$ (P95: 5.1\%, P99: 6.5\%), where CIs of adjacent levels still do not overlap.

\section{Results}\label{sec:results}
\pgfplotsset{
  scaling panel/.style={width=\linewidth, height=2.8cm, xlabel={$n$}, xmin=10, xmax=115, ymin=0, ymax=145,
    xtick={25,50,100}, ylabel={E2E latency (ms)}, ylabel shift=-3pt, grid=both,
    grid style={line width=0.2pt, draw=gray!25}, minor grid style={line width=0.1pt, draw=gray!15},
    tick label style={font=\scriptsize}, label style={font=\scriptsize}},
}
\newcommand{\plotci}[3]{%
  \addplot[name path=#2_up, draw=none, forget plot] table[x=n, y expr=\thisrow{#2}+\thisrow{#2ep}]{#1};
  \addplot[name path=#2_down, draw=none, forget plot] table[x=n, y expr=\thisrow{#2}-\thisrow{#2em}]{#1};
  \addplot[black, fill opacity=0.15, forget plot] fill between[of=#2_up and #2_down];
  \addplot[black, only marks, mark=#3, thick, mark size=2pt, forget plot,
    error bars/.cd, y dir=both, y explicit, error mark options={rotate=90, mark size=1.5pt, thick, draw=black}]
    table[x=n, y=#2, y error plus=#2ep, y error minus=#2em]{#1};
}
\pgfplotstableread{
n  p50  p50ep p50em p95  p95ep p95em p99   p99ep p99em
25  18.8  0.2   0.2   33.9  0.6   0.5   50.2   1.1   0.9
50  18.5  0.2   0.3   37.3  0.7   0.8   54.5   1.2   1.2
100 24.5  0.8   0.7   73.6  3.8   3.7   121.8  8.3  7.4
}\pubtable
\pgfplotstableread{
n  p50  p50ep p50em p95  p95ep p95em p99   p99ep p99em
25  14.7  0.1   0.2   25.9  0.4   0.5   38.1   0.8   0.8
50  18.3  0.3   0.3   36.6  0.9   0.8   53.8   1.3   1.3
100 26.2  0.5   0.4   64.6  2.2   1.8   94.9   3.1   3.0
}\subtable
\pgfplotstableread{
n  p50  p50ep p50em p95  p95ep p95em p99   p99ep p99em
25  22.4  0.4   0.3   51.2  1.3   1.3   75.9   2.0   2.0
50  30.8  1.0   0.9   82.1  4.0   3.7   121.3  5.6   5.9
}\attrtable

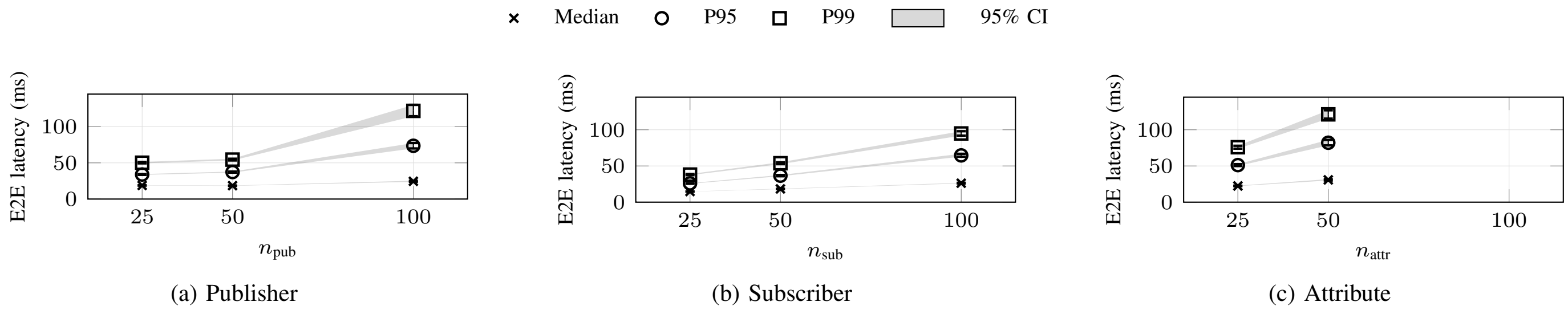
\begin{figure*}[!t]
\centering
\pgfplotslegendfromname{sharedlegend_scaling}\\[-2pt]
\subfloat[Publisher]{%
\begin{tikzpicture}
\begin{axis}[scaling panel, width=0.33\textwidth, xlabel={$n_\text{pub}$}, legend to name=sharedlegend_scaling, legend columns=-1,
    legend style={draw=none, font=\scriptsize, column sep=1em}]
\plotci{\pubtable}{p50}{x}\plotci{\pubtable}{p95}{o}\plotci{\pubtable}{p99}{square}
\addlegendimage{only marks, mark=x, thick, black}\addlegendentry{Median}
\addlegendimage{only marks, mark=o, thick, black}\addlegendentry{P95}
\addlegendimage{only marks, mark=square, thick, black}\addlegendentry{P99}
\addlegendimage{area legend, draw=none, fill=black!15}\addlegendentry{95\% CI}
\end{axis}
\end{tikzpicture}\label{fig:scale-pub}}\hfill
\subfloat[Subscriber]{%
\begin{tikzpicture}
\begin{axis}[scaling panel, width=0.33\textwidth, xlabel={$n_\text{sub}$}]
\plotci{\subtable}{p50}{x}\plotci{\subtable}{p95}{o}\plotci{\subtable}{p99}{square}
\end{axis}
\end{tikzpicture}\label{fig:scale-sub}}\hfill
\subfloat[Attribute]{%
\begin{tikzpicture}
\begin{axis}[scaling panel, width=0.33\textwidth, xlabel={$n_\text{attr}$}]
\plotci{\attrtable}{p50}{x}\plotci{\attrtable}{p95}{o}\plotci{\attrtable}{p99}{square}
\end{axis}
\end{tikzpicture}\label{fig:scale-attr}}
\caption{Steady-state E2E latency of the stable scenarios: mean across 250 runs of the per-run median, P95, and P99, with distribution-free 95\% bootstrap CIs (shaded bands connect CIs for readability only). Overloaded load levels (e.g., $n_\text{attr}=100$) are omitted, as no steady-state value is defined for them. Non-scaled dimensions are fixed at $n_\text{pub}=50$, $n_\text{sub}=50$, $n_\text{attr}=10$.}
\label{fig:scaling}
\end{figure*}

\subsection{Scaling of Stable Scenarios}
In all three dimensions, performance loss first becomes visible in the tail (Fig.~\ref{fig:scaling}): the median steady-state E2E latency grows moderately (at most $1.8\times$), whereas the gap to the P95 and P99 widens. The subscriber dimension grows almost steadily, its E2E latency tracking the packet volume (Table~\ref{tab:levels}). The publisher dimension stays flat and then rises sharply at $n=100$: while the packet rate grows by a factor of approximately 1.7 (175.9 to 294.5\,packets/s), the P99 more than doubles. The attribute dimension is the most sensitive, with only two stable levels. Run-to-run variance increases with load (widening CIs). 

\begin{table}[!t]
\centering
\caption{Load Levels and PEP Throughput: Median Rate (Packets/s) of \texttt{PUBLISH} and \texttt{SUBSCRIBE} Packets of Both Directions Entering Evaluation After Warm-Up. Brackets: Overloaded, Excluding Timed-Out Packets. Publisher and Subscriber $n=50$: Independent Run Sets of the 50/50/10 Configuration.}
\label{tab:levels}
\footnotesize
\setlength{\tabcolsep}{4pt}
\begin{tabular}{@{}l ccccc@{}}
\toprule
\textbf{Scaled dim.} & \textbf{25} & \textbf{50} & \textbf{100} & \textbf{200} & \textbf{400}\\
\midrule
Publisher  & 105.9 & 175.9 & 294.5 & (535.3) & --\\
Subscriber & 84.0  & 168.8 & 333.3 & (682.3) & (759.0)\\
Attribute  & 173.5 & 165.8 & (171.8) & (51.3) & --\\
\bottomrule
\end{tabular}
\end{table}

\subsection{Capacity Boundaries}
The clearly overloaded scenarios are $n_\text{pub}=200$, $n_\text{sub}=400$, and $n_\text{attr}=200$. In all of them, the across-run window median rises throughout the test with a wide 10th--90th-percentile band, which we attribute to a queue that never drains. Around 80\,s, the median decreases, which we attribute to the PEP's 30\,s timeout removing waiting packets. The scenarios $n_\text{sub}=200$ and $n_\text{attr}=100$ behave differently: the median decreases over time, but the band stays wide and intersects the window P95, i.e., some runs already overload the system. We classify them conservatively as overloaded. Let $n^{*}_x$ be the smallest load in dimension $x$ without a steady state. The borderline levels give $50<n^{*}_\text{attr}\le100$ and $100<n^{*}_\text{sub}\le200$; since $n_\text{pub}=100$ is stable and $n_\text{pub}=200$ clearly overloaded, $100<n^{*}_\text{pub}\le200$. The factor-2 grid limits the resolution of all three intervals.

\emph{Packet loss.} To measure loss, we repeated all scenarios (250 runs each) with identical broker, PEP, and PDP versions on a different load-generator host; median latencies were 2.5--4.5\,ms lower, with an unchanged classification. Comparing the deliveries expected from each run's topics, filters, and policies with those recorded by subscribers, stable scenarios missed at most 0.03\%, all in the first second before subscriptions took effect, with no PDP timeouts. The borderline scenarios lost 0.05\% ($n_\text{sub}=200$, no timeouts) and 0.24\% ($n_\text{attr}=100$), the overloaded ones 1.6\% ($n_\text{pub}=200$), 25.5\% ($n_\text{sub}=400$), and 54.1\% ($n_\text{attr}=200$). No bad-actor message was delivered in any of the 3,247 runs of this campaign (13 scenarios $\times$ 250 runs; 3 runs with incomplete logs excluded).

\subsection{Saturation Mechanisms}
\begin{figure*}[!t]
\centering
\subfloat[PEP, publishers]{\includegraphics[width=0.128\textwidth]{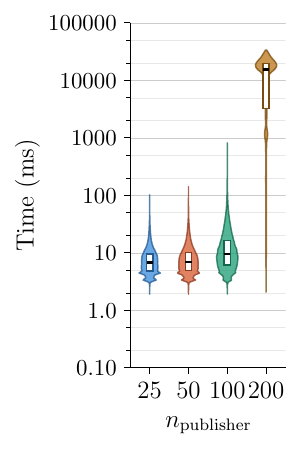}}\hfill
\subfloat[PDP, publishers]{\includegraphics[width=0.128\textwidth]{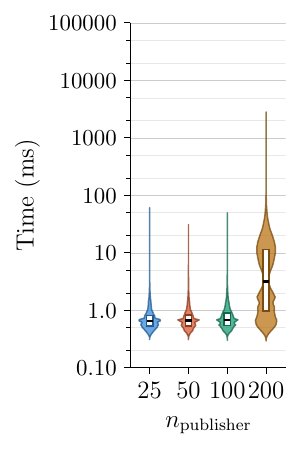}}\hfill
\subfloat[PEP, subscribers]{\includegraphics[width=0.128\textwidth]{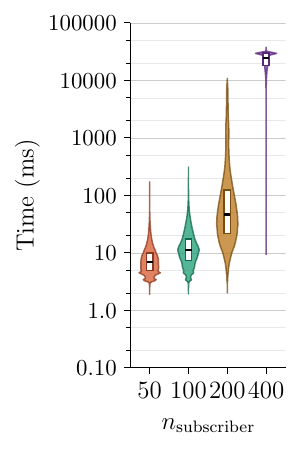}}\hfill
\subfloat[PDP, subscribers]{\includegraphics[width=0.128\textwidth]{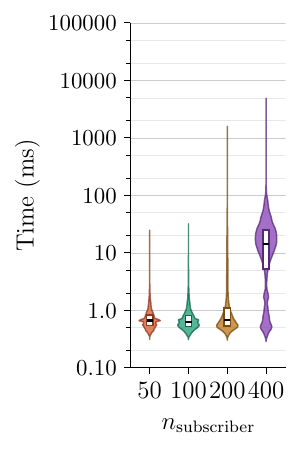}}\hfill
\subfloat[PEP, attributes]{\includegraphics[width=0.128\textwidth]{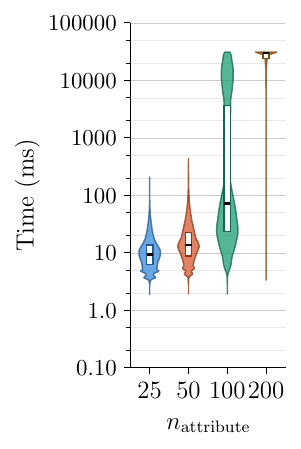}}\hfill
\subfloat[PDP, attributes]{\includegraphics[width=0.128\textwidth]{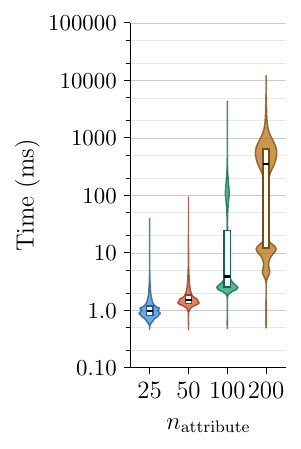}}
\caption{Per-packet PEP processing time (including waiting for the PDP) and PDP evaluation time (batch evaluation time divided by batch size) per scaled dimension (log scale; black line: median; white box: IQR; warm-up excluded; colors: load levels; $n_\text{sub}=25$ not shown in (c)--(d)). Overloaded levels are dominated by queuing (PEP) and resource exhaustion on the evaluation host (PDP).}
\label{fig:violins}
\end{figure*}

The per-packet PEP processing and PDP evaluation times (Fig.~\ref{fig:violins}) point to two different saturation mechanisms. For publishers and subscribers, most packets in stable scenarios are evaluated by the PDP in under 1\,ms regardless of load, whereas the PEP processing time increases. This is consistent with a \emph{throughput bottleneck} in the PEP--PDP request path: queuing arises outside Rego evaluation, whose cost per request stays constant. The measured PDP time excludes OPA's HTTP and JSON handling, and without per-container CPU measurements, we cannot separate the request path from CPU contention among broker, PEP, and PDP on the shared core. The highest stable PEP throughput was 333\,packets/s at $n_\text{sub}=100$ (Table~\ref{tab:levels}); overloaded runs still processed more packets per second, so the sustainable rate lies above this value but below the rates at which the system overloaded. Batching, designed on a more powerful machine, does not help here: at these rates, most batches contain a single packet. For attributes, the PDP evaluation time itself increases---the whole distribution shifts upward---consistent with a \emph{complexity bottleneck} in policy evaluation, where latency grows even under low load. Since attributes and policy expressions were scaled together (one expression per attribute), their effects cannot be separated.

\subsection{Cost of Enforcement}
Compared with the baseline, enforcement adds a load-dependent rather than a constant latency (Table~\ref{tab:overhead}): the overhead factor reaches $7.0\times$ for the median and $15.6\times$ for the P99, growing with load; in absolute terms, enforcement adds 10--21\,ms to the median and 31--114\,ms to the P99 of the stable scenarios. Scenarios overloaded with enforcement remained stable on the baseline, so enforcement shifts the capacity boundary downward. The attribute dimension has no baseline, since attributes are only evaluated during enforcement. The baseline follows the fan-out per message: its median rises with subscribers (4.3 to 8.6\,ms; fan-out 1.9 to 29.9) and falls with publishers (5.3 to 3.0\,ms; fan-out 4.6 to 3.1), where higher message rates also amortize fixed broker costs.

\begin{table}[!t]
\centering
\caption{Mean of Per-Run Median and P99 E2E Latency (ms) With (ON) and Without (OFF) Enforcement and Overhead Factor; ``--'': Overloaded With Enforcement}
\label{tab:overhead}
\footnotesize
\setlength{\tabcolsep}{3.5pt}
\begin{tabular}{@{}l r r r r r r r@{}}
\toprule
& & \multicolumn{3}{c}{\textbf{Median}} & \multicolumn{3}{c}{\textbf{P99}}\\
\cmidrule(lr){3-5}\cmidrule(lr){6-8}
\textbf{Dim.} & \textbf{$n$} & \textbf{OFF} & \textbf{ON} & \textbf{Factor} & \textbf{OFF} & \textbf{ON} & \textbf{Factor}\\
\midrule
\multirow{4}{*}{Pub.}
 & 25  & 5.3 & 18.8 & 3.5$\times$ & 8.7  & 50.2  & 5.8$\times$\\
 & 50  & 4.8 & 18.5 & 3.9$\times$ & 8.7  & 54.5  & 6.3$\times$\\
 & 100 & 3.5 & 24.5 & 7.0$\times$ & 7.8  & 121.8 & 15.6$\times$\\
 & 200 & 3.0 & --   & --          & 8.2  & --    & --\\
\midrule
\multirow{5}{*}{Sub.}
 & 25  & 4.3 & 14.7 & 3.4$\times$ & 6.8  & 38.1  & 5.6$\times$\\
 & 50  & 4.8 & 18.3 & 3.8$\times$ & 8.8  & 53.8  & 6.1$\times$\\
 & 100 & 5.4 & 26.2 & 4.9$\times$ & 10.6 & 94.9  & 9.0$\times$\\
 & 200 & 6.6 & --   & --          & 16.5 & --    & --\\
 & 400 & 8.6 & --   & --          & 24.7 & --    & --\\
\bottomrule
\end{tabular}
\end{table}

\section{Discussion}\label{sec:discussion}
\subsection{Answering the Research Questions}
\emph{RQ1:} ABAC is the most suitable model (Section~\ref{sec:choice}); its expressiveness enables message policies, and RQ2 quantifies its evaluation cost (no other model was measured). \emph{RQ2:} The design meets requirements R1--R6 (Section~\ref{sec:requirements}), as validated by 16 functional test cases and by the bad-actor checks of the load test. It runs on a single Raspberry Pi~4 core within the capacity boundaries of Section~\ref{sec:results}, limited by PEP--PDP throughput and policy complexity.

\emph{Prior results.} Prior evaluations differ in hardware, broker, and workload (Table~\ref{tab:related}), so absolute values are not comparable, but the trends agree: as in~\cite{la_marra_improving_2017} on a Raspberry Pi~3, decision cost grows with attributes, and as in~\cite{colombo_access_2018}, latency through the proxy grows with load. 

\subsection{Deployment Viability and Guidelines}
CSMIM cabin traffic figures are not publicly available. Client numbers likely exceed our boundaries, but the limit is an aggregate packet rate, not a client count: if clients publish below 1\,Hz, proportionally more of them fit within the same rate, which remains to be validated. For the evaluated platform, we derive four guidelines: 1) keep the aggregate evaluation rate below the highest stable rate of 333\,packets/s; 2) keep attributes and policy expressions per decision at or below 50, as 100 overloaded the system (possibly too few for complex access control); 3) size against P95/P99, where degradation appears first; and 4) if these limits are too low, relax the single-core assumption or enlarge the 2\,ms batching window (the latter helps only if more packets arrive per window); neither was measured.

\subsection{Fail-Safe Behavior Under Overload}
Beyond the boundaries, packets time out and are dropped: no packet is delivered without a positive PDP decision, and overload looks like denial. Confidentiality is preserved, but availability and MQTT delivery guarantees are not. Uncontrolled loss may hit important non-safety packets (safety is outside CSMIM's scope~\cite{csmim_standard}). Prioritization, e.g., by a client's position in the cabin hierarchy, would address this; existing MQTT prioritization schemes~\cite{akshatha_priority-enabled_2024, patti_priomqtt_2024} do not consider CSMIM.

\subsection{Limitations}
\emph{External validity.} All data stem from a single synthetic testbed; absolute values depend on the hardware, and whether the relative scaling transfers to certified cabin hardware remains to be verified. The publishing rate (1\,Hz) and the bad-actor share (5\%) were fixed. The latter may matter because an OPA rule holds as soon as one body evaluates to true, so a denied request may require evaluating all bodies. The topology was an exemplary one from an industry partner, and no real CSMIM cabin traffic was available. Authentication via mutual TLS is out of scope; deployed on the same core, its processing cost would add to the reported latencies. Airworthiness certification of the solution is not addressed. Runtime context updates and message policies were not load-tested; as each rule adds one attribute lookup and comparison per delivery, we expect message-policy cost to grow linearly with rules and fan-out.

\emph{Internal validity.} Attributes and policy expressions were scaled together. The DA policy treats \texttt{data} and \texttt{restricted/data} alike, so CSMIM's rule against wildcard subscriptions to restricted data is not enforced separately. Classifying $n_\text{sub}=200$ and $n_\text{attr}=100$ as overloaded is a conservative choice that could be interpreted differently and affects the reported overhead factors. 

\section{Conclusion}\label{sec:conclusion}
CSMIM leaves the design of access control open. This paper proposes an ABAC-based Zero Trust authorization solution that authorizes every \texttt{PUBLISH} and \texttt{SUBSCRIBE} through a transparent proxy, without changes to brokers or to clients that do not use message policies. It also introduces message policies, which let publishers restrict individual messages without prior registration or key exchange. Among ACL, RBAC, ABAC, UCON, and CapBAC, only ABAC satisfies both ZT's dynamic, context-aware policies and the cabin requirements.

On a single Raspberry Pi~4 core, the capacity boundaries lie at 50--100 attributes, 100--200 subscribers, and 100--200 publishers around a 50/50/10 configuration. The publisher and subscriber dimensions are consistent with a throughput limit in the PEP--PDP request path, with a highest stable rate of 333\,packets/s, whereas the attribute dimension is limited by growing policy-evaluation cost. No unauthorized message was delivered in any run. Beyond the boundaries, the system fails safe, preserving confidentiality at the cost of availability; deployments should therefore stay within the measured stable range and be sized against tail latency.

Beyond the cabin, these results show that per-packet ABAC enforcement for MQTT is feasible on a single embedded core if deployments are sized by aggregate packet rate and policy complexity rather than by client count alone. Future work should separate the effects of attributes and policy expressions to guide efficient policy design, add prioritization for overload situations, and address the ZTA stages excluded here: authentication and trust evaluation based on access decision data.

\bibliographystyle{IEEEtran}
\bibliography{cite/cite,cite/references}

\end{document}